\documentclass[aps,prd,reprint,superscriptaddress,floatfix]{revtex4-2}

\usepackage{graphicx}
\usepackage{amsmath,amssymb}
\usepackage{bm}
\usepackage{xcolor}
\usepackage[normalem]{ulem}
\usepackage[colorlinks=true,allcolors=blue]{hyperref}

\begin{document}

\title{CMB lensing by cosmic voids derived from the distribution of rich clusters}

\author{Facundo Toscano}
\email[Corresponding author: ]{facundo.toscano@mi.unc.edu.ar}
\affiliation{Instituto de Astronom\'ia Te\'orica y Experimental (IATE), CONICET-UNC, C\'ordoba, Argentina}

\author{Franco M. Caporaso}
\email{fmcaporaso@mi.unc.edu.ar}
\affiliation{Instituto de Astronom\'ia Te\'orica y Experimental (IATE), CONICET-UNC, C\'ordoba, Argentina}

\author{Diego Garcia Lambas}
\email{diego.garcia.lambas@unc.edu.ar}
\affiliation{Instituto de Astronom\'ia Te\'orica y Experimental (IATE), CONICET-UNC, C\'ordoba, Argentina}
\affiliation{Observatorio Astron\'omico de C\'ordoba (OAC), UNC, C\'ordoba, Argentina}

\author{Andr\'es N. Ruiz}
\affiliation{Instituto de Astronom\'ia Te\'orica y Experimental (IATE), CONICET-UNC, C\'ordoba, Argentina}
\affiliation{Observatorio Astron\'omico de C\'ordoba (OAC), UNC, C\'ordoba, Argentina}

\author{Mart\'in Makler}
\affiliation{Centro Brasileiro de Pesquisas F\'isicas, Rio de Janeiro, Brazil}

\author{Gabriela A. Marques}
\affiliation{Centro Brasileiro de Pesquisas F\'isicas, Rio de Janeiro, Brazil}

\author{Mart\'in de los Rios}
\affiliation{Instituto de Astronom\'ia Te\'orica y Experimental (IATE), CONICET-UNC, C\'ordoba, Argentina}

\date{\today}

\begin{abstract}
We present CMB lensing measurements using voids identified in the Wen \& Han cluster catalog.
Through the \textsc{Sparkling} algorithm we have identified large cosmic voids, with radii between 35 and $70\,h^{-1}$Mpc, in the redshift range $[0.1, 0.5]$. For this sample, we measure the mean CMB lensing convergence profile using the \textit{Planck} PR4 lensing map, obtaining a detection with a signal-to-noise ratio of 5.4 relative to a $\Lambda$CDM template, and a significance of $4.5\sigma$ within the void radius without assuming any template. We also use the BOSS galaxy catalogs to derive a void sample as a comparison sample, and we analyze the ACT DR6 CMB lensing data to compare with \textit{Planck} data. We find results consistent with the WH--PR4 measurement when the BOSS voids are cross-correlated with the PR4 map and when the WH-cluster voids are cross-correlated with ACT DR6, although in the latter case the smaller ACT footprint limits the significance. To test the robustness of our results, we have applied the same pipeline to the Websky $\Lambda$CDM simulation.
We obtain results remarkably consistent with the observations, with an amplitude ratio of the observed profile relative to the simulation $A = 1.50 \pm 0.34$ 
Finally, we fit the mean void density profiles to characterize our results. These results show the power of a set of large cosmic voids identified by an up-to-date galaxy cluster catalog to produce an observable lensing imprint, as well as the ability of voids derived from simulated cold dark matter halos to reproduce the observations within the uncertainties. Further cosmological research may benefit from using this approach in upcoming large-scale surveys at higher redshift.
\end{abstract}

\maketitle

\section{Introduction}
\label{sec:Introduction}

The first wide galaxy redshift surveys revealed that matter in the Universe is organized into a cosmic web of galaxy clusters, filaments, and vast under-dense regions known as cosmic voids~\cite{Joeveer1978,Gregory1978}. The Cosmic Microwave Background (CMB)---whose detection~\cite{Penzias1965} provided key evidence for the hot Big Bang model~\cite{Gamow1946,Alpher1948}---offers a complementary view of this matter distribution, and cross-correlations between CMB maps and Large-Scale Structure (LSS) tracers have become one of the most widely used tests of our cosmological model. Among LSS tracers, cosmic voids are sensitive to the growth of structure\cite{Correa2019_AP, Contarini2022}, the dark matter distribution \cite{Fang2019, Martin2025}, dark energy \cite{Pisani2015, Cai2015}, and the sum of neutrino masses \cite{Contarini2021, Vielzeuf2023, sar2026towards}, while being less affected by non-linear gravitational evolution and baryonic physics than galaxies or the inner regions of clusters~\cite{MonteroDorta2025_bias, Alfaro2026}. The reader can refer to \cite{Contarini2026} for an up-to-date review on these subjects.

Along their path to the observer, CMB photons are affected by the mass fluctuations associated to the LSS, which generates secondary anisotropies. The Integrated Sachs--Wolfe (ISW) effect~\cite{SachsWolfe1967} arises from the decay of gravitational potentials at late times and is therefore a direct probe of dark energy. Stacking analyses of large voids have reported an ISW amplitude in excess of the $\Lambda$CDM expectation~\cite{Kovacs2019,Hang2021,Kovacs2022a}. A related case is the CMB Cold Spot, which has been interpreted as the imprint of a super-void along the line of sight~\cite{Masina2009,Szapudi2015}, although Garcia Lambas et al.~\cite{GarciaLambas2024} give an alternative explanation in terms of local extragalactic foregrounds associated with nearby galaxies. Among these secondary anisotropies, one of great importance is the gravitational lensing effect on the CMB, as it acts as a complementary probe that traces the total projected mass between us and the last-scattering surface. Cross-correlations between CMB lensing convergence maps and LSS tracers have been used to measure the masses of dark matter halos and galaxy clusters~\cite{Raghunathan2019,Planck2016XXIV,Ansarinejad2024,Hadzhiyska2025}, the masses and ellipticities of clusters and their surrounding mass distribution~\cite{Toscano2023}, and the matter content of cosmic filaments~\cite{Li2026} as well as an excess around quasar pairs relative to isolated quasars~\cite{Richarte2025}.
While these overdense structures produce a positive convergence, voids act as diverging lenses and leave a negative $\kappa$ imprint on the CMB. This signal has been detected by stacking voids identified with different algorithms in several galaxy surveys~\cite{Cai2017,Raghunathan2020,Vielzeuf2021,Demirbozan2024}.
Some of these analyses found amplitudes about 20\% below the $\Lambda$CDM prediction~\cite{Hang2021, Kovacs2022b}, while more recent measurements with larger samples and calibrated mocks are consistent with it~\cite{Sartori2025}. In this list, it is worth highlighting the work by Richarte et al. 2026 (in preparation), which studies voids identified with DESI DR1 quasars at $1<z<2$, detecting a CMB lensing signal at $7.5\sigma$, with an amplitude $A = 1.09 \pm 0.14$, in full agreement with the $\Lambda$CDM model.

Voids have mostly been identified in wide-area galaxy surveys, such as SDSS~\cite{York2000,Abazajian2009}, BOSS~\cite{Dawson2013}, and DES~\cite{Flaugher2005,DES2016,DES2022}. Since voids range from tens to hundreds of megaparsecs in size, their identification requires large survey volumes, tracer densities high enough to resolve their inner structure, and accurate redshifts to locate their centers along the line of sight. A wide redshift range is also needed to follow the evolution of void properties, which are sensitive to dark energy and modified gravity. Galaxy clusters offer an alternative way of tracing voids. Because clusters are rare, highly biased tracers of the highest density peaks, the voids they define are very large. These regions can still contain galaxies and groups, but above the radius at which Poisson fluctuations of the sparse cluster population could produce spurious detections, they form a robust sample of large-scale under-densities.

The cluster catalog of Wen \& Han~\cite{WenHan2024} (WH, hereafter) makes this approach possible. It contains about 1.58 million clusters identified in the DESI Legacy Imaging Surveys DR9 and DR10~\cite{Dey2019}, with photometric redshift uncertainties of $\sigma_z \simeq 0.01$ and spectroscopic redshifts from the 2MASS Redshift Survey~\cite{Huchra2012}, SDSS DR17~\cite{SDSS17}, and the DESI Early Data Release~\cite{DESI-EDR}. To our knowledge, voids identified in a cluster catalog of this size have not yet been cross-correlated with CMB lensing maps. In the redshift range used in this work, $0.1<z<0.5$, 35.7\% of the clusters have spectroscopic redshifts. The WH footprint covers approximately $25\,192\,{\rm deg}^2$, which overlaps with 85.7\% of the Planck PR4 lensing footprint and 91.6\% of the ACT DR6 footprint; the latter corresponds to only $\sim$8310\,deg$^2$, which limits the number of voids available for the ACT analysis (Sec.~\ref{sec:res_act}). With 1.58 million clusters, WH is one of the largest cluster samples available for cross-correlation with CMB lensing.

In this work, we present the CMB lensing convergence profile of voids identified with galaxy clusters over a large fraction of the sky. We identify voids in WH with the \textsc{Sparkling} algorithm~\cite{Ruiz2015,Ruiz2019} and stack the \textit{Planck} Public Release~4 (PR4)~\cite{Planck-PR4} and Atacama Cosmology Telescope Data Release~6 (ACT)~\cite{ACT-DR6} lensing maps at their positions. To test the robustness of the signal, we compare it with (i) the profile measured with the same pipeline around voids identified in the final data release of the SDSS-III Baryon Oscillation Spectroscopic Survey (BOSS-DR12) \citep{Dawson2013,boss_dr12} galaxy catalog, (ii) the profiles obtained by applying the same void identification and stacking pipeline to the Websky simulations~\cite{Websky-simulations}, and (iii) empirical predictions based on the density profiles of the void samples.
Upcoming surveys will deliver cluster catalogs of comparable or larger size, so cluster-defined voids can become a useful complement to galaxy-defined voids in CMB lensing studies with next-generation experiments~\cite{PerezSar2026}.

The stacking of the lensing maps, the convergence profiles and their covariances, for both the observations and the Websky simulation, are computed with the \textsc{VACIOS} (\textbf{V}oid-\textbf{A}veraged \textbf{C}onvergence \textbf{I}n
\textbf{O}bservation\textbf{S}) pipeline\footnote{\textit{Vac\'ios} is the Spanish word for \textit{voids}.}, publicly available at \url{https://github.com/facutoscano/VACIOS} (see Data and code availability).

This paper is organized as follows. Section~\ref{sec:Data} describes the data and simulations used in our analysis; Sec.~\ref{sec:Method} outlines the method used to estimate the $\kappa$ profiles and their significance as well as the density profiles; Sec.~\ref{sec:Results} presents our results; and Sec.~\ref{sec:Conclusions} summarizes our conclusions.

\section{Data and Simulations}
\label{sec:Data}

Voids were identified using the \textit{Sparkling} spherical void finder with the WH cluster catalog and the BOSS galaxy catalog. \textit{Planck} PR4 CMB lensing data were used to measure convergence profiles, while \textit{Planck} PR3 data were used for validation and robustness tests. The obtained profiles were compared with the convergence map from the Websky simulation, where voids were identified in the halo catalog of that simulation using the same method.

\subsection{Void catalogs}
\label{Voids}
The publicly available algorithm \textsc{Sparkling}\footnote{\url{https://gitlab.com/andresruiz/Sparkling}} was designed to identify spherical under-dense regions in galaxy surveys and in the dark matter distribution~\cite{Ruiz2015, Ruiz2019}. It uses a Voronoi tessellation to estimate the local density field (through the inverse of the Voronoi cell volume), places candidate spheres and iteratively computes the integrated density contrast, expanding the radius until a given under-density threshold is reached. In this work we use an integrated density contrast of $\Delta < -0.9$. Due to the stochasticity in the identification, mainly in the re-centering process, to obtain a reliable void catalog the identifier is run $N_{\rm s}=100$ times with different random seeds. Voids that are recovered in a large fraction of these realizations are the most reliable ones for the analysis. We use two methods to build a single void sample:
\begin{itemize}
    \item \textit{Concatenation.} We combine the 100 into a single sample. We do not use the information of individual voids, since they do not have enough signal-to-noise ratio on their own, and we work with stacked profiles. Concatenating the catalogs therefore lets the voids found at approximately the same position and with the same radius in many realizations dominate the stack---statistically speaking---over those that appear only sporadically: each void is effectively weighted by the number of realizations in which it is detected. Repeated detections of the same void are not independent; we therefore estimate the uncertainties of the concatenated stack with the jackknife method (Sec.~\ref{sec:errors}), whose spatial regions contain all the detections of a given void.
    \item \textit{Density-based clustering.} We identify the repeated detections of each void with the DBSCAN algorithm~\cite{Ester1996}, applied to the comoving Cartesian positions of the void centers from all realizations. We use the DBSCAN algorithm from the \texttt{scikit-learn} library~\cite{scikit-learn} to study the stability of the positions of void centers. It depends on two parameters: a linking length $\epsilon$ and a minimum number of neighbor positions, which we set to $f_{\min} N_{\rm s}$. A void center with at least $f_{\min} N_{\rm s}$ centers (itself included) within a distance $\epsilon$ is a core point; concentrations are formed by core points closer than $\epsilon$ to each other, together with their neighbors, and centers not attached to any concentrations are discarded. Each concentration of void centers defines one void, whose angular position is the mean unit vector of the member centers and whose redshift and radius are the mean values over the members. 
    
\end{itemize}
DBSCAN is well suited to this problem for several reasons. First, it does not require the number of voids to be fixed in advance, unlike partition methods such as $k$-means. Second, the minimum number of neighbors works as a persistence criterion: a void is kept only if it is recovered at nearly the same position in a fraction $\gtrsim f_{\min}$ of the realizations, so voids that depend on the random initial centers are removed as noise. Third, the clustering is done in three-dimensional comoving space rather than on the sky, which prevents merging voids that are aligned along the line of sight but lie at different redshifts. Finally, there is a clear separation of scales: the scatter of the center of a given void among realizations is small compared with its radius, whereas distinct voids in a single realization are separated by at least the sum of their radii, so a single linking length $\epsilon \ll R_{\rm v}$ separates them cleanly. The values of $\epsilon$ and $f_{\min}$ depend on the tracer density and are given for each catalog below.

The two methods lead to consistent stacked lensing profiles (Section~\ref{sec:res_robust}), which shows that our results do not depend on how the final void sample is built.

\subsubsection{Wen \& Han galaxy cluster catalog}
\label{WenHan}

Clusters from the WH catalog were used as tracers of the underlying density field. We restrict our analysis to the redshift range $0.1 < z < 0.6$, where the sample provides the highest fraction of spectroscopic measurements across a wide area of the sky. Even with this redshift cut, the structure traced by these clusters is significantly affected by photometric redshift errors and sparsity: for $\sigma_z \simeq 0.01$, the line-of-sight scatter at $z \simeq 0.4$ is $\sim 25\,h^{-1}$Mpc, comparable to the radius of the smallest voids. This leads us to keep only voids with $R_{\rm v} > 35\,h^{-1}$Mpc that lie within the angular mask of the catalog out to one void radius ($1\,R_{\rm v}$). 

The final sample is built as described above, with $\epsilon = 8\,h^{-1}$Mpc and $f_{\min} = 0.4$, in the redshift range $0.1<z<0.5$ and with radii $35<R_{\rm v}<70\,h^{-1}$Mpc. It contains 720 voids, of which 641 are in the PR4 coverage and 117 in the common ACT and PR4 coverage. 

\subsubsection{BOSS galaxy catalog}
\label{BOSS}
We also use the BOSS-DR12 combined final catalog \citep{boss_dr12}, which comprises almost $1.2 \times 10^6$ galaxies with redshifts between $0.2$ and $0.75$, with an angular footprint of $9329~{\rm deg}^2$ between Northern and Southern galactic caps. The final sample is built as described above, with $\epsilon = 8\,h^{-1}$Mpc and $f_{\min} = 0.4$, in the redshift range $0.2<z<0.5$ and with radii $35<R_{\rm v}<70\,h^{-1}$Mpc, in order to be comparable with the WH void sample. It contains 168 voids, of which 148 are in the PR4 coverage and 20 in the common ACT and PR4 coverage.

\subsection{CMB lensing maps}
\label{LensingMaps}

CMB photons emitted at the last-scattering surface are affected on their way to us by both the expansion of the Universe and the structures they cross along
their path~\cite{Blanchard1987}. Gravitational lensing remaps the image of the last-scattering surface, which correlates CMB modes that would otherwise be
independent and introduces secondary anisotropies. The lensed temperature $T$ in a direction $\hat{n}$ is given by the unlensed temperature $\tilde{T}$ at a position shifted by the deflection angle $\nabla\phi$,
\begin{equation}
    T(\hat{n}) = \tilde{T}\big(\hat{n} + \nabla\phi(\hat{n})\big),
    \label{eq:remap}
\end{equation}
where $\phi$ is the lensing potential~\cite{Lewis2006}. In a spatially flat universe and in the Born approximation, the lensing potential is a weighted integral of the gravitational potential from the observer to the last-scattering surface,
\begin{equation}
    \phi(\hat{n}) = -2\int_0^{\chi_*} d\chi\,
    \frac{\chi_*-\chi}{\chi_*\,\chi}\,
    \Psi\big(\chi\hat{n};\, \eta_0-\chi\big),
    \label{eq:phi}
\end{equation}
where $\chi$ is the comoving distance, $\chi_*$ is the comoving distance to the last-scattering surface, and $\Psi$ is the Weyl potential evaluated at the position $\chi\hat{n}$ and at the conformal time $\eta = \eta_0-\chi$, with $\eta_0$ the conformal time value today.

The Weyl potential relates to the matter density contrast $\delta$ through the Poisson equation,
\begin{equation}
    \nabla^2 \Psi(\chi\hat{n};\eta) = \frac{3 H_0^{2}\,\Omega_m}{2\,a(\eta)}\,
    \delta(\chi\hat{n};\eta),
    \label{eq:poisson}
\end{equation}
where $\nabla^2$ is the comoving Laplacian, $H_0$ is the Hubble constant, $\Omega_m$ is the present-day matter density parameter, and $a(\eta)$ is the scale factor.

The observable we use is the lensing convergence, $\kappa = -\frac{1}{2}\nabla^2_{\hat{n}}\phi$, where $\nabla^2_{\hat{n}}$ is the Laplacian on the sphere. In harmonic space,
\begin{equation}
    \kappa_{LM} = \frac{L(L+1)}{2}\,\phi_{LM},
    \label{eq:klm}
\end{equation}
where $L$ and $M$ are the multipole indices of the reconstructed lensing field.

\subsubsection{Planck PR4}
\label{PlanckPR4}
The \textit{Planck} Collaboration released the reconstructed convergence multipoles $\kappa_{LM}$ from the 2018 data (PR3)~\cite{Planck-PR3}, which can be converted into \texttt{HEALPix}~\cite{Healpix} maps. Instead of these coefficients, our baseline analysis uses the reconstruction of Ref.~\cite{Planck-PR4}, obtained from the \textit{Planck} PR4 (NPIPE) maps, which increases the reconstruction signal-to-noise ratio by almost 20\%.

The reconstruction is noise dominated on most scales. To downweight noise-dominated modes, we apply a Wiener filter to the convergence multipoles,
\begin{equation}
    W_L = \frac{C_L^{\kappa\kappa,{\rm fid}}}{C_L^{\kappa\kappa,{\rm fid}} + N_L^{\kappa\kappa}},
    \label{eq:wiener}
\end{equation}
where $C_L^{\kappa\kappa,{\rm fid}}$ is the convergence power spectrum of the fiducial cosmology and $N_L^{\kappa\kappa}$ is the reconstruction noise power spectrum. Although a noise spectrum is released with the PR4 reconstruction, we estimate $N_L^{\kappa\kappa}$ empirically from the data to include all contributions to the power of the reconstructed map beyond the fiducial lensing signal. We synthesize the PR4 minimum-variance convergence map from the released multipoles at $N_{\rm side}=2048$, multiply it by the lensing mask $M(\hat{n})$, and compute its pseudo-power spectrum $\tilde{C}_L^{\kappa\kappa}$ up to $L_{\max}=2048$. We correct for the masked sky by the mean of the squared mask, $\hat{C}_L^{\kappa\kappa} = \tilde{C}_L^{\kappa\kappa}/\langle M^2\rangle$, and obtain the noise spectrum as
\begin{equation}
    N_L^{\kappa\kappa} = \hat{C}_L^{\kappa\kappa} - C_L^{\kappa\kappa,{\rm fid}},
    \label{eq:NL}
\end{equation}
where $C_L^{\kappa\kappa,{\rm fid}}$ is computed with \texttt{CAMB}~\cite{CAMB} for the \textit{Planck} 2018 best-fit $\Lambda$CDM cosmology~\cite{PR3-CosmoParams}. To reduce the scatter due to cosmic variance, we smooth $N_L^{\kappa\kappa}$ with a moving average of width $\Delta L = 50$ and set negative values to zero. We apply $W_L$ to the convergence multipoles up to $L_{\max}=2048$, without any additional cut in $L$, and build the final Wiener-filtered map at $N_{\rm side}=2048$. The same filter is applied to the Websky convergence maps, both without noise and with a Gaussian noise realization drawn from $N_L^{\kappa\kappa}$.

To test the robustness of our results, we also use the following public PR3
lensing products~\cite{Planck-PR3}:
\begin{itemize}
    \item the baseline minimum-variance (MV) reconstruction, Wiener-filtered with the released noise spectrum $N_L^{\kappa\kappa}$ (the same is done for the products below, each with its own released noise spectrum, except for the joint MV+CIB reconstruction);
    \item the reconstruction from the tSZ-deprojected temperature map;
    \item the joint MV and cosmic infrared background (CIB) reconstruction, which is released already Wiener-filtered and is therefore used without further filtering;
    \item the MV reconstruction with inhomogeneous noise filtering;
    \item the MV reconstruction without masking tSZ clusters.
\end{itemize}

Each lensing product is released with its own analysis mask, which we apply to the corresponding map when stacking. For the main measurement with PR4, voids and random centers are selected on the PR4 lensing mask, which retains 67\% of the sky. For the robustness test, instead, we stack all six maps (PR4 and the five PR3 products) on the same set of voids: a void is kept only if at least 90\% of its disc of radius $2.5\,R_{\rm v}$ lies within the intersection of the six masks, which retains 59\% of the sky, and the random centers are drawn from the same region. This leaves 560 WH and 132 BOSS voids, compared with 641 and 148 on the PR4 mask alone. In this way, differences between the profiles come only from the maps and not from the void samples. We follow the same approach when comparing ACT and PR4 (Section \ref{sec:res_act}), where both maps are stacked on the voids within the intersection of the ACT and PR4 footprints, yielding 117 WH and 20 BOSS voids.

\subsubsection{ACT DR6}
\label{ACTDR6}
As an independent check of the \textit{Planck} results, we use the CMB lensing convergence map from ACT DR6~\cite{ACT-DR6, MacCrann2024}. The map was reconstructed from night-time temperature and polarization observations at $90$ and $150$ GHz and covers $\sim 9000\,{\rm deg}^2$. Only CMB multipoles in the range $600 < \ell < 3000$ enter the reconstruction: larger scales are dominated by atmospheric noise and Galactic foregrounds, while smaller scales are excluded to limit contamination from the tSZ effect, the CIB, and radio sources. The quadratic estimator is built only from cross-correlation between independent data splits, which makes the reconstruction insensitive to the modeling of instrumental noise, and is profile-hardened to further suppress extragalactic foreground biases~\cite{MacCrann2024}. The resulting map is signal dominated for $L<150$, i.e., on angular scales of $\gtrsim 1^\circ$.

We build the map at $N_{\rm side}=512$, and apply the DR6 lensing mask, which retains 23\% of the sky.

\subsection{Websky Simulations}
\label{Websky}
As a further consistency test, the Websky simulations~\cite{Websky-simulations} are employed. These provide a full-sky halo catalog and the corresponding CMB lensing convergence map for a flat $\Lambda$CDM cosmology with $\Omega_m = 0.31$, $\Omega_b = 0.049$, $h=0.68$, $\sigma_8 = 0.81$, and $n_s = 0.965$. We identify voids in the Websky halo catalog following the same method as Sec.~\ref{Voids}, using the most massive halos within $0.1 < z < 0.6$ as tracers of the LSS chosen to match the number density of the WH clusters. 
The resulting Websky void catalog follow the distributions of redshift and radius of the WH voids,
containing 3184 voids with $35<R_{\rm v}<70\,h^{-1}$Mpc in the redshift range $0.1<z<0.5$ over the full sky. To compare with each data set, we keep the voids that have at least 95\% of their disc of radius $1\,R_{\rm v}$ within the WH (BOSS) footprint and that lie in the PR4 coverage, which leaves 1553 (734) voids, and 393 (114) in the common ACT and PR4 coverage.
We note that the void number density is about $2.4$ times higher than the data, possibly caused by photometric-redshift errors which smear the tracer distribution along the line of sight on scales comparable to the void radius. 

The Websky convergence map is computed in the Born approximation. Halos that subtend more than one pixel are painted with NFW profiles, while unresolved halos and the rest of the matter distribution (the field) follow the second-order Lagrangian perturbation theory density field~\cite{Websky-simulations}. The map is provided at $N_{\rm side}=4096$; we use its multipoles up to $L_{\max}=2048$ and build the maps at $N_{\rm side}=2048$. For the comparison with PR4, including the PR4 measurement in the common ACT and PR4 coverage, we apply the same Wiener filter and lensing mask used for the data. For the comparison with ACT, we apply only the ACT mask, without any filter; the ACT data are therefore compared with an unfiltered Websky convergence. 

To quantify the bias from extragalactic foregrounds in the ACT reconstruction, we also stack, at the positions of the Websky voids, a map reconstructed with the ACT DR6 pipeline from the Websky foregrounds alone (tSZ, CIB, and radio sources), without lensing. Any signal in this map is a foreground-induced bias in the ACT void profile.

\section{Method}
\label{sec:Method}

\subsection{CMB lensing profile}
\label{sec:profile}

\textit{Void selection.} In addition to the selection described in Sec.~\ref{Voids}, to avoid voids that are only partially covered by the lensing map, we only consider a void if at least 90\% of the disc of radius $2.5\,R_{\rm v}$ around its center lies inside the considered lensing mask (or the intersection of masks, when several maps are compared on the same voids).

\textit{Profile estimator.} For a void of comoving radius $R_{\rm v}$ at redshift $z_{\rm v}$, the angular radius is $\theta_{\rm v} = R_{\rm v}/\chi(z_{\rm v})$, where $\chi$ is the comoving distance in the fiducial cosmology (\textit{Planck} 2018 for the data and the Websky cosmology for the simulation). We measure the profile directly on the \texttt{HEALPix} pixels, ie. without using the gnomonic transformation. 
For each void $i$, we take all the pixels whose centers lie within $2.5\,\theta_{\rm v}$ of the void center and assign them to 18 rings of width $\Delta r = 0.14\,R_{\rm v}$ according to their exact angular distance to the center.
In ring $k$, let $N_{ik}$ be the total number of pixels, $n_{ik}$ the number of unmasked pixels, and $s_{ik}$ the sum of $\kappa$ over the unmasked pixels. The stacked profile is
\begin{equation}
    \kappa(r_k) = \frac{\sum_i s_{ik}/N_{ik}}{\sum_i n_{ik}/N_{ik}},
    \label{eq:profile}
\end{equation}
i.e., the mean of the ring averages $s_{ik}/n_{ik}$ weighted by the unmasked fraction of each ring, $f_{ik}=n_{ik}/N_{ik}$. Every void therefore has the same weight in units of $r/R_{\rm v}$, and partially masked rings are down-weighted. This estimator uses every map pixel once per ring and avoids both the resampling of the map and the distortions of a planar projection.

As a cross-check, we also measure the profile from stacked gnomonic patches of side $5\,\theta_{\rm v}$ centered on each void, co-added pixel by pixel (Sec.~\ref{sec:res_robust}). The resolution of the patches is limited so that they never over-sample the map. Apart from this cross-check, we use the stacked patches only to display the two-dimensional images.

\textit{Filtering.} The quadratic-estimator maps are Wiener filtered (Sec.~\ref{PlanckPR4}): PR4 with the noise spectrum estimated from the data, and the PR3 variants with their own released noise spectra. The joint MV+CIB map is used as released, since it is already filtered. For ACT DR6 we use a Wiener-filtered version of the released convergence multipoles (Sec.~\ref{ACTDR6}).

\textit{Background subtraction.} Additive contributions not related to the voids (mean-field residuals, large-scale modes of the map, and the effect of the mask) are removed by subtracting the mean profile measured at random positions,
\begin{equation}
    \Delta\kappa(r_k) = \kappa(r_k) - \langle\kappa_{\rm rand}(r_k)\rangle .
    \label{eq:deltakappa}
\end{equation}
The random catalogs are built to reproduce the void sample as closely as possible. Each of the $N_{\rm rand}=300$ realizations assigns the redshifts and radii of the real voids, randomly permuted, to positions drawn uniformly within the intersection of the lensing mask and the angular footprint of the tracer survey. The footprint is approximated by the \texttt{HEALPix} pixels occupied by the tracers: the WH clusters at $N_{\rm side}=64$ and, for BOSS, the void centers of the 100 realizations at $N_{\rm side}=16$. Each random position must pass the same 90\% coverage criterion as the voids. Hence, $\langle\kappa_{\rm rand}\rangle$ is the mean of the filtered map over the region where the voids actually lie, for the same distribution of angular sizes.

\subsection{Error estimation}
\label{sec:errors}
We use two covariance estimates, which capture different contributions.

\textit{Random positions.} The scatter of the $N_{\rm rand}$ random stacks gives the covariance of the profile due to the reconstruction noise and to the lensing by uncorrelated structures along the line of sight, for fixed angular sizes and footprint.  Writing $\mathbf{d}_j=\boldsymbol{\kappa}_j-\langle\boldsymbol{\kappa}_{\rm rand}\rangle$ for the deviation of the $j$-th random stack from the mean, and accounting for the subtraction of the random mean in Eq.~(\ref{eq:deltakappa}), the covariance of $\Delta\kappa$ is
\begin{equation}
    C^{\rm rand} = \frac{1+N_{\rm rand}^{-1}}{N_{\rm rand}-1}
    \sum_{j=1}^{N_{\rm rand}} \mathbf{d}_j\,\mathbf{d}_j^{T} .
    \label{eq:crand}
\end{equation}
This is the covariance of the profile under the null hypothesis of no correlation between voids and convergence, and it is the one we use for all the statistics below.

\textit{Jackknife.} We split the void sample into $N_{\rm JK}=60$ sky regions (or one region per void when there are fewer than 60 voids) with a $k$-means clustering of the void positions on the sphere and compute the profile leaving out one region at a time,
\begin{equation}
    C^{\rm JK} = \frac{N_{\rm JK}-1}{N_{\rm JK}}
    \sum_{k=1}^{N_{\rm JK}}
    \left(\boldsymbol{\kappa}_{(k)}-\bar{\boldsymbol{\kappa}}\right)
    \left(\boldsymbol{\kappa}_{(k)}-\bar{\boldsymbol{\kappa}}\right)^T .
    \label{eq:jk}
\end{equation}
Unlike $C^{\rm rand}$, the jackknife also includes the sample variance of the void population. However, it is estimated from only $N_{\rm JK}$ realizations for $N_{\rm bins}=18$ bins: its inverse is noisy (the Hartlap factor~\cite{Hartlap2007} is $0.69$ for $N_{\rm JK}=60$) and it is not defined when $N_{\rm JK}\le N_{\rm bins}+2$, as for the 20 BOSS voids in the ACT coverage. We therefore use $C^{\rm JK}$ only as a consistency check of $C^{\rm rand}$, and all the results are based on $C^{\rm rand}$. Since repeated detections of a void in the concatenated sample fall in the same region, the jackknife is also the covariance we use for the concatenated stack (Sec.~\ref{sec:res_robust}).

\textit{Detection significance.} We test the measured profile against zero with
\begin{equation}
    \chi^2 = h\,\Delta\boldsymbol{\kappa}^{T}\left(C^{\rm rand}\right)^{-1}\Delta\boldsymbol{\kappa},
    \qquad
    h = \frac{N_{\rm rand}-N_{\rm bins}-2}{N_{\rm rand}-1},
    \label{eq:chi2}
\end{equation}
where $h$ is the Hartlap factor~\cite{Hartlap2007}, which corrects the bias of the inverse of a covariance estimated from a finite number of realizations. With $N_{\rm bins}=18$ and $N_{\rm rand}=300$, $h=0.94$. We evaluate Eq.~(\ref{eq:chi2}) over the full radial range and also over the void interior, $r<R_{\rm v}$ (7 bins). We compute the probability to exceed (PTE) of $\chi^2$ both from the $\chi^2$ distribution with $N_{\rm bins}$ degrees of freedom and empirically, from the distribution of $\chi^2$ of the random stacks themselves. For the empirical distribution, each random stack is treated as the data and compared with the mean and covariance of the other $N_{\rm rand}-1$ stacks, which avoids the underestimate of the PTE that occurs when the realizations are compared with a covariance computed from themselves. With $N_{\rm rand}=300$, the empirical PTE can only be resolved down to $1/(N_{\rm rand}+1)\simeq3\times10^{-3}$ ($\simeq 3\sigma$). Where it can be resolved, it agrees with the PTE of the $\chi^2$ distribution, which we therefore quote throughout. We quote the significance as the two-sided Gaussian equivalent of the PTE.

\textit{Amplitude.} The $\chi^2$ against zero does not use the shape of the expected signal. To quantify the signal with a single parameter, we fit the measured profile with a template $\mathbf{t}$, the profile of the Websky voids measured with the same pipeline on the noiseless Websky convergence map filtered with the same $W_L$ as the data (Sec.~\ref{Websky}):
\begin{equation}
    A = \frac{\mathbf{t}^{T}\hat{C}^{-1}\Delta\boldsymbol{\kappa}}{\mathbf{t}^{T}\hat{C}^{-1}\mathbf{t}},
    \qquad
    \sigma_A = \left(\mathbf{t}^{T}\hat{C}^{-1}\mathbf{t}\right)^{-1/2}
    \label{eq:amplitude}
\end{equation}
where $\hat{C}^{-1} = h\left(C^{\rm rand}\right)^{-1}$. The detection significance is $A/\sigma_A$. When we quote $A$ as a measurement, we also propagate the uncertainty of the template, estimated from the random stacks of the Websky run.

\textit{Comparison of profiles.} To compare two profiles, $a$ and $b$, we use the same statistic with $\Delta\boldsymbol{\kappa}=\Delta\boldsymbol{\kappa}_a-\Delta\boldsymbol{\kappa}_b$. For independent profiles, such as data and simulation, $C=C^{\rm rand}_a+C^{\rm rand}_b$. For profiles measured on the same voids (different maps or estimators), the random realizations use the same positions, redshifts, and radii, since they are drawn with the same seeds in the same region; we therefore estimate $C$ as the covariance of the differences of the paired random stacks, $\mathbf{d}^{a}_j-\mathbf{d}^{b}_j$, which accounts for the correlation between the two profiles.

\textit{Null tests.} The random stacks themselves provide the first null test: after subtracting their mean, their distribution of $\chi^2$ must follow the expected one. For the \textit{Planck} maps, we also shift the void catalog rigidly in Galactic longitude by $N_{\rm rot}=30$ random angles uniformly distributed in $[10^\circ,350^\circ]$, keeping the latitudes, redshifts, and radii. This preserves the internal geometry of the catalog and, approximately, its distribution relative to the Galactic mask, while removing any physical correlation with the lensing field; the mean rotated profile must be consistent with zero. Rotations are not applied to ACT, which covers only part of the sky.

\subsection{Analytic profiles}
\label{sec:fit_method}
The stacked convergence profiles can be used to constrain the mean mass radial distribution of the voids. In the Born approximation, and treating each void as a thin lens at redshift $z_{v}$, the convergence is proportional to the projected mass density contrast,
\begin{equation}
    \kappa(r) = \frac{\Sigma(r)}{\Sigma_{\mathrm{c}}},
\end{equation}
where $r$ is the comoving projected distance to the void center and $\Sigma_{\mathrm{c}}$ is the critical surface mass density given by
\begin{equation}
    \Sigma_{\mathrm{c}} = \frac{c^2}{4\pi G}\,
    \frac{\chi_*}{(1+z_{v})\,\chi_{v}\,(\chi_* - \chi_{v})},
\end{equation}
with $\chi_{v} \equiv \chi(z_{v})$ and $\chi_*$ the comoving distance to the last-scattering surface.

The surface density $\Sigma$ is the line-of-sight projection of the three-dimensional density contrast of the void. Assuming spherical symmetry, the comoving distance $\tilde{r}$ from the void center to any point can be decomposed into its projection $r$ on the plane of the sky and its component $x$ along the line of sight, $\tilde{r}^2 = r^2 + x^2$, so that
\begin{equation}
    \label{eq:sigma_integration}
    \Sigma(r) = \bar{\rho}_{\mathrm{m}} \int
    \delta\!\left(\sqrt{r^2 + x^2}\right) \mathrm{d}x,
\end{equation}
where $\bar{\rho}_{\mathrm{m}} = \Omega_{\mathrm{m}}\rho_{\mathrm{crit},0}$ is the comoving mean matter density, $\delta(\tilde{r})$ is the spherically matter density contrast of the void. Since $\delta$ is defined relative to the cosmic mean, $\Sigma(r)$ is a projected density contrast, negative inside voids, and it is comparable to the background-subtracted profile $\Delta\kappa$ of Eq.~\eqref{eq:deltakappa}.

We model the lensing signal with empirical spherical density profiles $\delta(\tilde r)$, whose parameters describe the features of the density distribution, such as the depth of the central under-density and the extent and slope of the radial density profile. To stack voids of different sizes, we express $r$ and $x$ in units of $R_v$, which introduces a factor $R_v$ in Equation \eqref{eq:sigma_integration}. Given a density distribution, the model for the convergence of a stack is then
\begin{equation}
    \label{eq:kappa_model}
    \kappa_{\mathrm{model}}(r/R_v) = 2 \, \frac{R_v \, \bar{\rho}_{\mathrm{m}}}{\Sigma_{\mathrm{c}}} \int_{0}^{x_{\max}}
    \delta\!\left(\sqrt{r^2 + x^2}\right) \mathrm{d}x,
\end{equation}
where $R_v$ is the median void radius of the stacked profile, $\Sigma_{\mathrm{c}}$ is calculated using the mean redshift of the sample, and the distances inside the integral are in units of the void radius. In practice we calculate the projection up to a maximum distance $x_{\max}=100$ in units of $R_v$.  

Several void density profiles have been proposed in the literature; here we focus on two widely used models. The first is the so-called `universal profile' proposed by \cite{Hamaus2014a} (HSW) to match dark matter-only simulations:
\begin{equation}
    \label{eq:HSW}
    \delta_{\mathrm{HSW}} (r/R_v) = \delta_c \frac{1-\left( r/r_s\right)^{\alpha}}{1+(r/R_v)^{\beta}}.
\end{equation}
It has four free parameters: the value of the density contrast at the void center $\delta_c$, a scale radius $r_s$ at which $\delta(r\!=\!r_s)=0$, and the inner slope $\alpha$ and outer slope $\beta$ of the profile. These parameters are not entirely independent: for the profile to be physically meaningful, we require $\alpha>1$ and verify $\beta>\alpha$.

The second model is the profile proposed by \cite{Paz2013} (P13), calibrated on spherical voids in mock catalogs and tested against SDSS data. We generalize it by introducing a multiplicative parameter $\delta_c$ that sets the void depth:
\begin{equation}
    \label{eq:P13}
    \delta_{\mathrm{P13}}(r/R_v) = \delta_c \left[ \frac{1}{2}\left(1 - \operatorname{erf}(S \,y)\right)
          - \frac{S}{3\sqrt{\pi}}\, e^{-(S\, y)^2} \right]
\end{equation}
where
\begin{equation}
    y \equiv \ln\!\left(\frac{r}{r_s}\right),
    \qquad
\end{equation}
The free parameters of this model are the central density contrast $\delta_c$, a scale radius $r_s$, and a steepness coefficient $S$. Note that \cite{Paz2013} defines the model for the integrated density contrast, while Eq.~(\ref{eq:P13}) corresponds to the `differential' density contrast, obtained from their Eq.~(4). Unlike $r_s$ in the HSW model, the P13 scale radius marks the center of the transition of the integrated profile, $\delta_{\rm P13}$ vanishes at $r_0 = r_s\, e^{y_0}$, where $y_0$ is the solution of
\begin{equation}
    \frac{1}{2}\,\mathrm{erfc}(S y_0) = \frac{S}{3\sqrt{\pi}}\, e^{-(S y_0)^2},
\end{equation}
which depends only on $S$.

The convergence profiles are fitted with these density radial models using a Markov chain Monte Carlo (MCMC) sampling of the posterior, with the Gaussian log-likelihood:
\begin{equation}
    \ln \mathcal{L}(\Delta \boldsymbol{\kappa} | \vartheta) = -\frac{h}{2}\, \mathbf{r}^{T} \boldsymbol{C}^{-1}\, \mathbf{r},
    \qquad
    \mathbf{r} = \Delta \boldsymbol{\kappa} - \boldsymbol{\kappa}_{\mathrm{model}}(\vartheta),
\end{equation}
where $\vartheta$ is the vector of free parameters, $\Delta \boldsymbol{\kappa}$ is the estimated convergence profile, and $\kappa_{\mathrm{model}}(\vartheta)$ is calculated with Equation \eqref{eq:kappa_model} using the density profiles of Equations \eqref{eq:HSW} and \eqref{eq:P13}. We use the full covariance matrix $C^{\mathrm{rand}}$ to account for correlations between radial bins.

MCMC sampling is performed using the \texttt{emcee} package \citep{ForemanMackey2013} with 64 walkers per profile. We adopt uniform priors on all free parameters, with the bounds listed in Table~\ref{tab:priors}. The walkers are initialized around a fiducial guess within these bounds and run for an initial burn-in phase of 500 steps, which are discarded, followed by a production run of 5000 steps per walker. To assess the goodness of fit, we compute the reduced $\chi^2_{\nu}$ of each fit, with $18$ radial bins minus the number of free parameters as degrees of freedom, and inspect the residuals.

The model in Eq.~(\ref{eq:kappa_model}) does not include the Wiener filter applied to the data, which suppresses convergence at small scales. The estimated parameters, and in particular $\delta_c$, are therefore effective values for the filtered profiles.  To quantify this effect, we fit the noiseless Websky convergence around the same voids with and without the PR4 Wiener filter. Since the two profiles share the same voids and the same convergence field, any difference between the fitted parameters is due to the filter alone. Section~\ref{sec:fit_results} shows that the filter reduces $\delta_c$ by a factor of $\simeq 2$, but with low impact on the P13 scale radius. Rather than including the filter in the model, we therefore compare the fits to the data with the fits to the filtered Websky template, which is processed in the same way as the data.

\begin{table}
\caption{Uniform priors adopted for the parameters of the void density models of Eqs.~\eqref{eq:HSW} and \eqref{eq:P13}. Radii are given in units of the void radius $R_v$.}
\label{tab:priors}
\begin{ruledtabular}
\begin{tabular}{llc}
Model & Parameter & Prior \\
\hline
HSW & $\delta_c$ & $\mathcal{U}(-1.0,\, 0.0)$ \\
    & $r_s$      & $\mathcal{U}(0.5,\, 2.5)$ \\
    & $\alpha$   & $\mathcal{U}(1.0,\, 15.0)$ \\
    & $\beta$    & $\mathcal{U}(1.0,\, 15.0)$ \\
\hline
P13 & $\delta_c$ & $\mathcal{U}(-1.0,\, 0.0)$ \\
    & $r_s$      & $\mathcal{U}(0.5,\, 2.5)$ \\
    & $S$        & $\mathcal{U}(0.0,\, 5.0)$ \\
\end{tabular}
\end{ruledtabular}
\end{table}

\section{Results}
\label{sec:Results}

In this section, we present the stacked CMB convergence profiles of the void catalogs constructed from the WH clusters and the BOSS galaxies. The void identification procedure and the corresponding samples, as well as the \textit{Planck} PR4 and ACT DR6 lensing convergence maps, are described in detail in Sec.~\ref{sec:Data}. Table~\ref{tab:detections} summarizes the samples and the detection statistics of each measurement.

\begin{table*}
\caption{\label{tab:detections} Detection statistics of the stacked profiles. $N_{\rm v}$ is the number of stacked voids and $N_{\rm WS}$ the number of Websky voids in the same footprint and coverage. $\chi^2$ is computed with Eq.~(\ref{eq:chi2}) for $N_{\rm bins}=18$ and for the 7 bins with $r<R_{\rm v}$; the significance is the two-sided Gaussian equivalent of the PTE of the $\chi^2$ distribution, which agrees with the empirical PTE from the random stacks. $A$ is the amplitude relative to the Websky template [Eq.~(\ref{eq:amplitude})], i.e., the noiseless Websky convergence filtered with the PR4 Wiener filter, in the same footprint and coverage; the quoted error is statistical and S/N$\,=A/\sigma_A$. Including the uncertainty of the template, $\sigma_A=0.34$ for WH$\times$PR4 and $0.58$ for BOSS$\times$PR4. $\chi^2_{\rm WS}$ is the $\chi^2$ of the difference between the observed profile and the template, for 18 bins. The ACT rows use the common ACT and PR4 coverage; since the ACT map has a different filter (Sec.~\ref{ACTDR6}), the PR4-filtered template does not apply to them, and the PR4 rows on the same voids give the comparison with Websky.}
\begin{ruledtabular}
\begin{tabular}{lccccccccc}
Case & $N_{\rm v}$ & $N_{\rm WS}$ & $\chi^2$ & Sig $[\sigma]$ & $\chi^2 \ (r <R_{\rm v})$ & Sig $[\sigma]$ & $A$ & S/N & $\chi^2_{\rm WS}$ \\
\hline
WH $\times$ PR4                & 641   & 1553  & 45.3/18   & 3.6   & 35.8/7    & 4.5   & $1.50 \pm 0.28$   & 5.4   & 17.2/18\\
BOSS $\times$ PR4              & 148   & 734   & 22.1/18   & 1.2   & 14.6/7    & 2.0   & $1.04 \pm 0.55$   & 1.9   & 17.8/18\\
WH $\times$ ACT                & 117   & --    & 15.2/18   & 0.5   & 7.4/7     & 0.9   & --                & --    & --     \\
WH $\times$ PR4 (ACT cov.)     & 117   & 393   & 11.4/18   & 0.2   & 7.6/7     & 0.9   & $0.76 \pm 0.66$   & 1.1   & 9.8/18 \\
BOSS $\times$ ACT              & 20    & --    & 26.1/18   & 1.7   & 14.3/7    & 2.0   & --                & --    & --     \\
BOSS $\times$ PR4 (ACT cov.)   & 20    & 114   & 12.5/18   & 0.2   & 2.2/7     & 0.1   & $0.89 \pm 1.20$   & 0.7   & 11.7/18\\
\end{tabular}
\end{ruledtabular}
\end{table*}

\subsection{Void lensing profiles in \textit{Planck} PR4}
\label{sec:res_pr4}

\begin{figure}[t]
\includegraphics[width=\columnwidth]{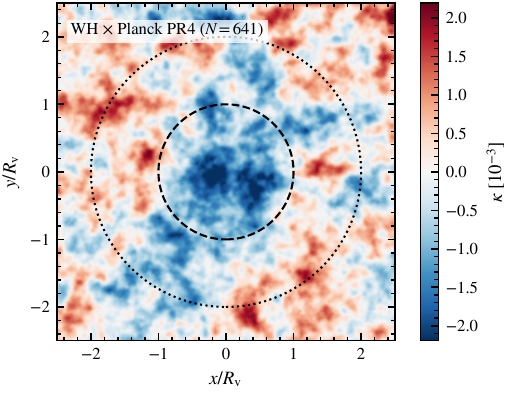}
\caption{\label{fig:stack}Stacked Wiener-filtered PR4 convergence around the 641 WH voids, in units of $R_{\rm v}$, after subtracting the mean profile of the random stacks. The dashed and dotted circles mark $1\,R_{\rm v}$ and $2\,R_{\rm v}$.}
\end{figure}

\begin{figure*}[t]
\includegraphics[width=\textwidth]{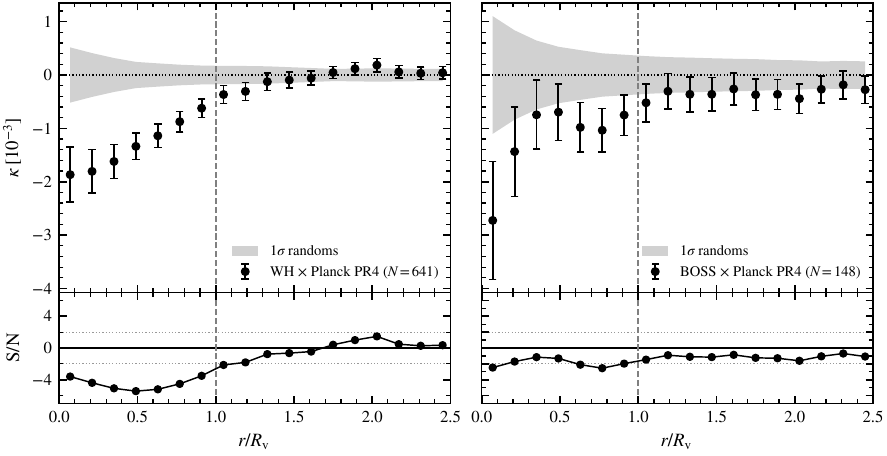}
\caption{\label{fig:prof_pr4}Net convergence profiles of the WH (left) and BOSS (right) voids on the PR4 map. Error bars are the square root of the diagonal of $C^{\rm rand}$; the shaded band is the $1\sigma$ scatter of a single random stack. The lower panels show the signal-to-noise ratio per bin.}
\end{figure*}

Figure~\ref{fig:stack} shows the stacked PR4 convergence around the WH voids, in units of the void radius, with a clear negative convergence within $1\,R_{\rm v}$.
The corresponding radial profiles are shown in Fig.~\ref{fig:prof_pr4}. 

The WH voids, identified with clusters, produce a negative convergence with a minimum of $\Delta\kappa=(-1.9\pm0.5)\times10^{-3}$ in the innermost bin, which rises monotonically and crosses zero at $r\simeq1.7\,R_{\rm v}$, i.e., the signal extends beyond the void radius. The profile is detected with $A/\sigma_A=5.4$; the $\chi^2$ against zero gives $3.6\sigma$ over the full radial range and $4.5\sigma$ within $R_{\rm v}$ (Table~\ref{tab:detections}). With the jackknife covariance we obtain $A=1.49\pm0.29$, in agreement with the random covariance $C^{\rm rand}$, so the sample variance of the void population does not contribute significantly to the uncertainty. 

The BOSS voids, identified with galaxies, give a noisier profile, with $\Delta\kappa=(-2.7\pm1.1)\times10^{-3}$ in the innermost bin and $\simeq-1\times10^{-3}$ out to $R_{\rm v}$, detected with $A/\sigma_A=1.9$ ($1.2\sigma$ and $2.0\sigma$ from the $\chi^2$ over the full range and within $R_{\rm v}$).

\subsection{Void lensing profiles in ACT DR6}
\label{sec:res_act}

\begin{figure*}[t]
\includegraphics[width=\textwidth]{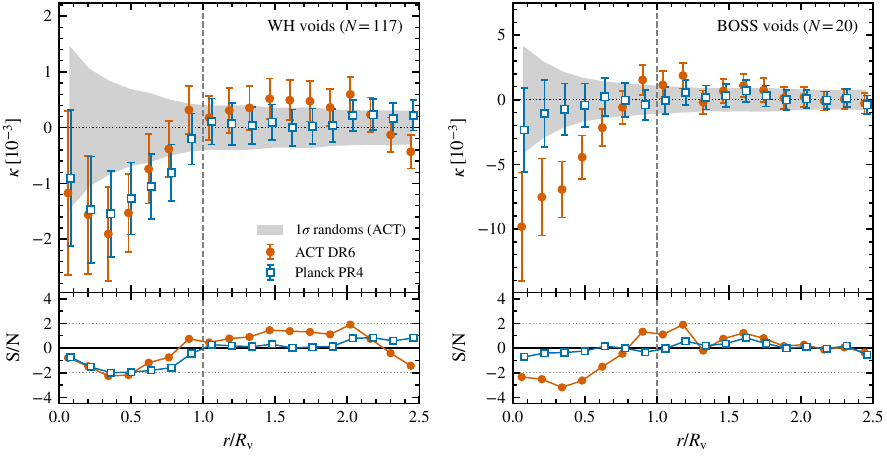}
\caption{\label{fig:act}Net convergence profiles of the WH (left) and BOSS (right) voids on ACT DR6 (circles) and PR4 (squares), on the common ACT and PR4 coverage. The shaded band is the $1\sigma$ scatter of a single ACT random stack; the lower panels show the signal-to-noise ratio per bin.}
\end{figure*}

To compare with ACT DR6, we restrict both maps to the common ACT and PR4 coverage, so that the same 117 WH and 20 BOSS voids are stacked on the two maps. Figure~\ref{fig:act} shows the profiles. For the WH voids, ACT and PR4 agree: since the random positions are the same for both maps, we compute the covariance of the difference from the differences of the paired random stacks, and obtain $\chi^2=14.0$ for 18 bins (PTE $=0.73$). Neither map detects the signal on this small sample ($0.5\sigma$ and $0.2\sigma$, respectively), in agreement with the Websky expectation (Sec.~\ref{sec:res_websky}). For the 20 BOSS voids, the ACT profile is deeper in the center, but the difference with PR4 is not significant ($\chi^2=24.0/18$, PTE $=0.16$). On the same voids, the signal-to-noise ratio per bin of ACT is comparable to that of PR4 (lower panels of Fig.~\ref{fig:act}): at the angular scale of the voids ($\theta_{\rm v}\sim2^\circ$), the higher resolution of ACT does not improve the measurement, which is limited by the number of voids within the ACT footprint.

\subsection{Robustness tests}
\label{sec:res_robust}

\textit{Null tests.} The mean profile of the 30 rotated catalogs is consistent with zero, with $\chi^2=19.6$ for $N_{\rm bins}=18$ (PTE $=0.36$) for WH and $\chi^2=19.5$ (PTE $=0.36$) for BOSS, using $C^{\rm rand}/N_{\rm rot}$ as covariance. The $\chi^2$ of the random stacks follows the expected distribution (mean 18.0, Kolmogorov--Smirnov $p=0.89$ for WH and $0.74$ for BOSS). Hence, we find no evidence of systematics associated with the map or the mask at the void positions. Note that the rotated catalogs must be compared with zero and not with $\langle\kappa_{\rm rand}\rangle$: the latter is the mean of the map over the WH footprint while the rotated voids fall largely outside it.

\begin{figure}[t]
\includegraphics[width=\columnwidth]{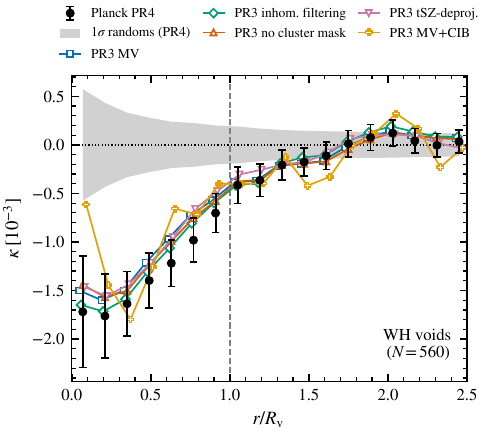}
\caption{\label{fig:planck_maps}Net convergence profiles of the 560 WH voids on the PR4 map (black, with error bars) and on the PR3 lensing products, measured on the same voids. The shaded band is the $1\sigma$ scatter of a single PR4 random stack.}
\end{figure}

\textit{Lensing reconstructions.} We repeat the measurement for the WH voids on the five PR3 products and on PR4, all on the same 560 voids, selected on the intersection of their masks. Figure~\ref{fig:planck_maps} shows the profiles. The PR3 MV, inhomogeneous-filtering, tSZ-deprojected, and no-cluster-mask reconstructions have the same shape as PR4: with the covariance of the difference estimated from the paired random stacks, $\chi^2=22.7$, $10.7$, $27.8$, and $22.5$ for 18 bins (PTE $=0.20$, $0.91$, $0.07$, and $0.21$). Their amplitudes are lower than that of PR4 by $14\pm5\%$, $9\pm7\%$, $29\pm9\%$, and $14\pm5\%$, respectively, as expected from the Wiener filter, which suppresses the signal more in the noisier PR3 reconstructions. In particular, the agreement of the tSZ-deprojected and the no-cluster-mask maps with the baseline shows that the tSZ emission of clusters does not bias the void profile. The joint MV+CIB map is not directly comparable, since it includes the CIB as an additional tracer of the matter field and therefore has a different transfer function ($\chi^2=40.4/18$ with respect to PR4); we show it for completeness.

\begin{figure}[t]
\includegraphics[width=\columnwidth]{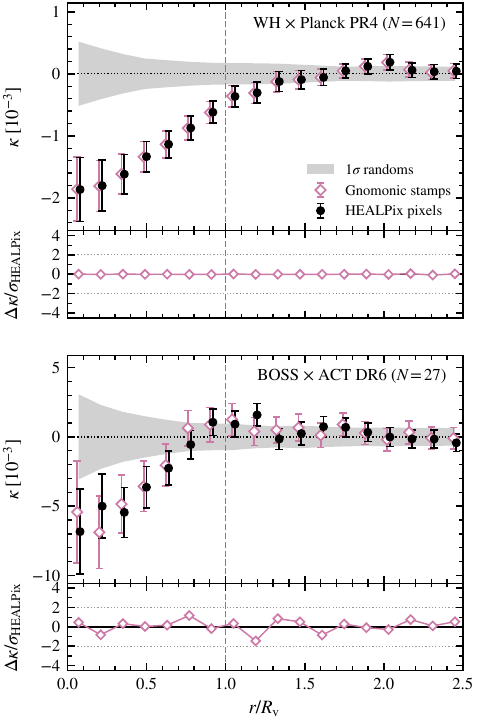}
\caption{\label{fig:estimators}Comparison between the profiles measured on the \texttt{HEALPix} pixels (baseline, circles) and from stacked gnomonic patches (diamonds), for the WH voids on PR4 (top) and the BOSS voids on ACT DR6 with its own mask (bottom). The shaded band is the $1\sigma$ scatter of a single random stack. The lower panels show the difference in units of the uncertainty of the \texttt{HEALPix} profile.}
\end{figure}

\textit{Profile estimator.} Figure~\ref{fig:estimators} compares the profiles obtained on the \texttt{HEALPix} pixels and from the stacked gnomonic patches. For PR4, the two estimators agree within $0.1\sigma$ in every bin ($\chi^2=18.8$ for 18 bins with the paired random stacks, PTE $=0.40$). For ACT, whose map we use at $N_{\rm side}=512$, the differences reach $1.4\sigma$ in individual bins for the 27 BOSS voids, but they are consistent with the different sampling of the map: with the paired random stacks, $\chi^2=15.6$ for 18 bins (PTE $=0.62$).

\begin{figure}[t]
\includegraphics[width=\columnwidth]{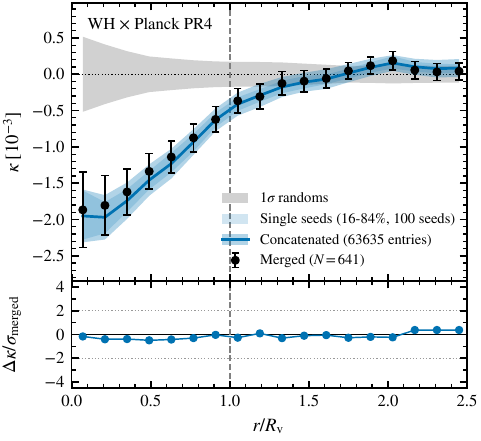}
\caption{\label{fig:concat}Net convergence profiles of the WH voids on PR4 for the merged catalog (points) and the concatenation of the 100 seeds (line, with jackknife uncertainty). The light blue band is the 16--84\% range of the profiles of the individual seeds, and the gray band is the $1\sigma$ scatter of a single random stack of the merged catalog. The lower panel shows the difference in units of the uncertainty of the merged profile.}
\end{figure}

\textit{Multi-seed catalog.} Figure~\ref{fig:concat} shows the profiles of the merged catalog and of the concatenation of the 100 seeds for the WH voids on PR4, which agree within 0.49$\sigma$ in every bin, so the merging does not affect the signal. The uncertainties of the concatenated stack are computed with the jackknife, since each void appears in several seeds (Sec.~\ref{sec:errors}); the shaded band shows the spread of the profiles of the individual seeds.

\subsection{Comparison with the Websky simulation}
\label{sec:res_websky}
We have run the same observational pipeline on the Websky simulation, with the same selection, estimator, randoms, and covariances as for the data, and with the Websky cosmology for all distances. We firstly identify Websky voids using the distribution of the most massive halos restricted to the same number density as the WH clusters (Sec.~\ref{Websky}); they are also constrained to follow the same redshift and radius distributions as the WH voids, with a number density about 2.4 times higher. We use this set of halos to derive comparable cluster-based cosmic voids. These simulated voids are then used for a fair comparison with both the WH and the BOSS samples, restricted to the corresponding footprint: a void is kept if at least 95\% of its disc of radius $R_{\rm v}$ lies inside the WH (or BOSS) footprint, which also defines the region of the randoms. We have considered three versions of the Websky convergence: (i) the noiseless map, with and without the PR4 Wiener filter; (ii) a PR4-like map, obtained by adding a Gaussian noise realization with the PR4 noise spectrum (Sec.~\ref{PlanckPR4}) and applying the same Wiener filter as for the data; and (iii) on the ACT footprint, a map without lensing in which the Websky extragalactic foregrounds are processed through the ACT DR6 reconstruction and filter, which measures the foreground bias of the ACT profile around voids.

\begin{figure*}[t]
\includegraphics[width=\textwidth]{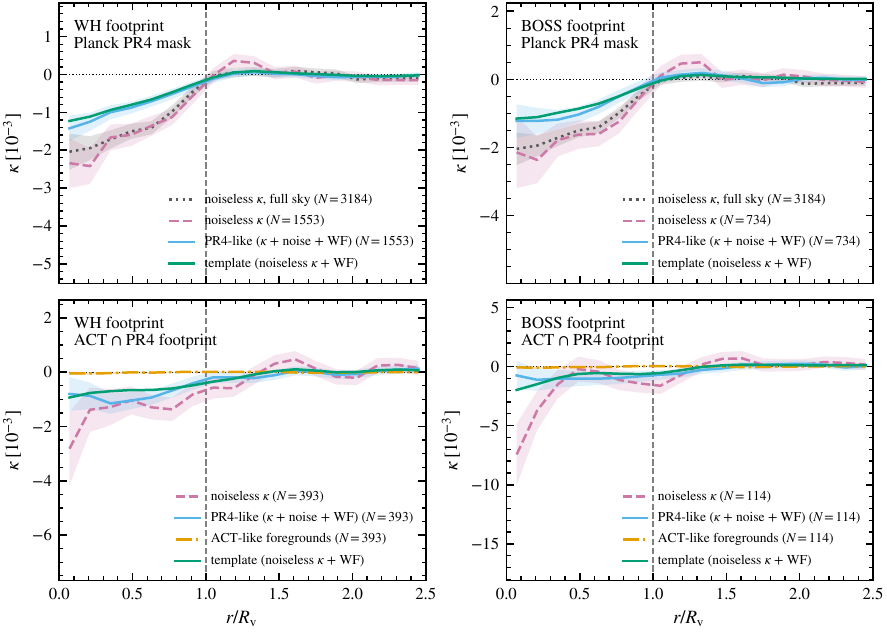}
\caption{\label{fig:websky}Convergence profiles of the Websky voids in the WH (left) and BOSS (right) footprints. Top: PR4 mask, for the noiseless convergence (also on the full sky) the PR4-like map (noise and Wiener filter), and the template, i.e., the noiseless convergence with the PR4 Wiener filter (green). Bottom: common ACT and PR4 coverage, also including the lensing-free ACT-like foreground map. Bands show the $1\sigma$ random uncertainty of each stack.}
\end{figure*}

\textit{Cosmic void profiles in the Websky simulation.} Figure~\ref{fig:websky} shows the profiles of the Websky voids. The noiseless profile in the WH and BOSS footprints is consistent with the full-sky one ($\chi^2=6.6$ and $7.3$ for 18 bins), so the footprint does not distort the profile. The PR4-like profile is consistent with the template, i.e., the noiseless profile with the same filter ($\chi^2=3.7$ and $11.6$ for 18 bins for WH and BOSS, with the covariance of the paired random stacks), so the noise does not bias the profile, while the Wiener filter reduces the central convergence by about 40\% and smooths the compensation ridge at $r\simeq1.2\,R_{\rm v}$.

\begin{figure}[t]
\includegraphics[width=\columnwidth]{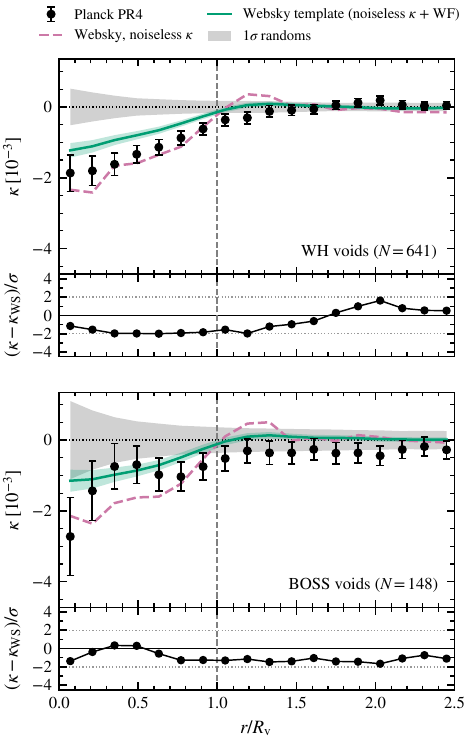}
\caption{\label{fig:websky_data}Data on PR4 (points) versus the Websky profiles in the same footprint, for the WH (top) and BOSS (bottom) voids: noiseless convergence (dashed) and template, i.e., the noiseless convergence with the PR4 Wiener filter (green, with its $1\sigma$ random uncertainty). The gray band is the $1\sigma$ scatter of a single random stack of the data. The lower panels show the difference between the data and the template in units of the uncertainty of the difference.}
\end{figure}

\begin{figure}[t]
\includegraphics[width=\columnwidth]{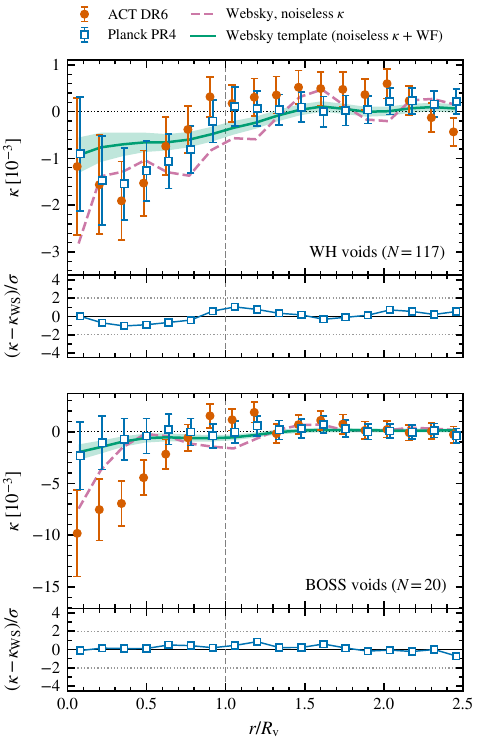}
\caption{\label{fig:websky_act}Same as Fig.~\ref{fig:websky_data}, on the common ACT and PR4 coverage, for ACT DR6 (circles) and PR4 (squares). The template has the PR4 filter and is not a model of the ACT map; the lower panels show the difference with the template only for PR4.}
\end{figure}

\textit{Observational data vs Websky simulations.} Figure~\ref{fig:websky_data} compares the data with the noiseless Websky profiles filtered with the PR4 Wiener filter, for the same footprint and coverage. For the WH voids we find $\chi^2=17.2$ for 18 bins (PTE $=0.51$) and an amplitude $A=1.50\pm0.34$, i.e., the data are consistent with the simulation, with a central convergence about 50\% larger. For the BOSS voids, $\chi^2=17.8$ (PTE $=0.47$) and $A=1.04\pm0.58$. The WH profile is also more extended than the Websky one: it remains negative out to $\simeq1.7\,R_{\rm v}$, while the Websky profile crosses zero at $\simeq R_{\rm v}$. On the ACT footprint (Fig.~\ref{fig:websky_act}), the PR4 profile of the same voids is consistent with Websky ($\chi^2=9.8/18$), with no significant signal in either the data or the simulation, which on 393 voids reaches only $2.2\sigma$ with the noiseless filtered map. We do not compare the ACT profile with Websky, since the template has the PR4 filter; the ACT profile is compared with PR4 on the same voids in Sec.~\ref{sec:res_act}.

\textit{Extragalactic foregrounds in ACT.} The stack of the lensing-free ACT-like foreground map at the positions of the Websky voids gives $\chi^2=13.5$ and $16.3$ against zero for 18 bins (PTE $=0.76$ and $0.57$) in the WH and BOSS footprints, with an amplitude below 3\% of the measured ACT profile at all radii and a random scatter of 3--4\% of that of the data. Hence, extragalactic foregrounds do not bias the ACT void profile at the precision of our measurement.

In summary, we find a statistically significant detection of a lensing convergence profile as a function of the projected distance to the void centers. As shown in Fig.~\ref{fig:prof_pr4}, the strong signal at small void-centric separations decreases smoothly and vanishes at $\simeq1.7\,R_{\rm v}$.

We stress that the voids identified from clusters show a higher lensing signal-to-noise ratio than the BOSS voids, mainly due to the larger number of voids: scaling the WH detection to the 148 BOSS voids gives $5.4\times\sqrt{148/641}\simeq2.6$, consistent with the measured $1.9\pm1$. On the same voids, ACT DR6 gives uncertainties comparable to those of \textit{Planck} PR4, and the ACT measurement is limited by the overlap with the WH footprint.

\subsection{Fitting the profiles}\label{sec:fit_results}
\begin{figure*}[t]
\includegraphics[width=\textwidth]{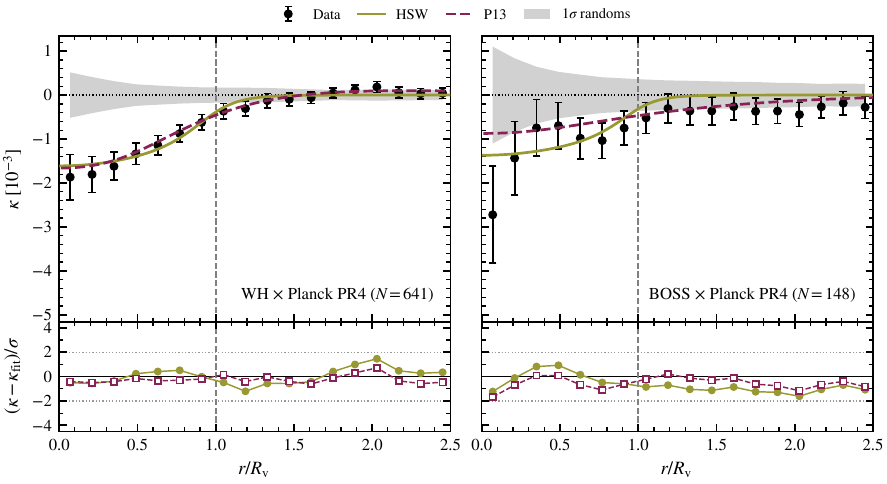}
\caption{\label{fig:fits}Fits of the HSW (solid) and P13 (dashed) void density profiles, projected with Eq.~(\ref{eq:kappa_model}), to the convergence profiles of the WH (left) and BOSS (right) voids on PR4. Lines show the best-fit models; points, error bars and gray band as in Fig.~\ref{fig:prof_pr4}. The lower panels show the residuals, data minus model, in units of the square root of the diagonal of $C^{\rm rand}$ (filled circles
for HSW, open squares for P13).}
\end{figure*}

The convergence profiles of the WH and BOSS voids on \textit{Planck} PR4 and the fitted models are shown in Figure~\ref{fig:fits}, together with the normalized residuals. We obtain reduced $\chi^2$ values close to unity ($\chi^2_{\nu} = 0.76$--$1.00$ for P13 and $0.92$--$1.17$ for HSW) and normalized residuals within $2\sigma$. For the observed samples, the P13 model gives slightly lower $\chi^2_{\nu}$ values despite having one fewer free parameter than HSW, although the difference is not large enough to favor one model over the other ($\Delta\chi^2 \simeq 1.4$ for WH$\times$PR4). At the current signal-to-noise, the posteriors of the HSW slopes $\alpha$ and $\beta$ follow their priors, so the inner shape of the profile is not constrained by the data, as this model is not fully representative of voids without a shell (Caporaso et al in prep.).

\begin{figure}[t]
\includegraphics[width=\columnwidth]{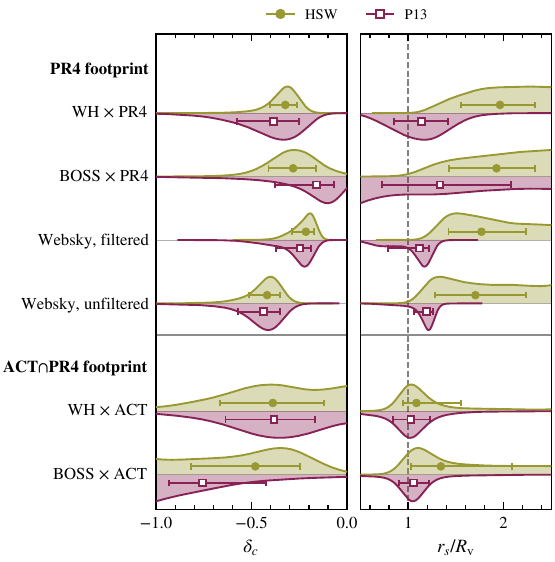}
\caption{\label{fig:params}Marginalized posteriors of the central density contrast $\delta_c$ (left) and the scale radius $r_s/R_{\rm v}$ (right) for the HSW (upper halves, filled circles) and P13 (lower halves, open squares) models. Each half shows the 1D posterior normalized to its peak, and the symbols with error bars show the median and the 16th--84th percentiles. The upper group shows the PR4 footprint: the WH and BOSS voids and, for the WH-like Websky voids, the noiseless convergence with and without the PR4 Wiener filter. The lower group
shows the voids on the ACT$\cap$PR4 footprint. The horizontal axes span the prior range, so flat halves indicate posteriors dominated by the prior. Note that $r_s$ does not correspond to the same scale in the two models (Sec.~\ref{sec:fit_method}).}
\end{figure}

\begin{figure}
\includegraphics[width=\columnwidth]{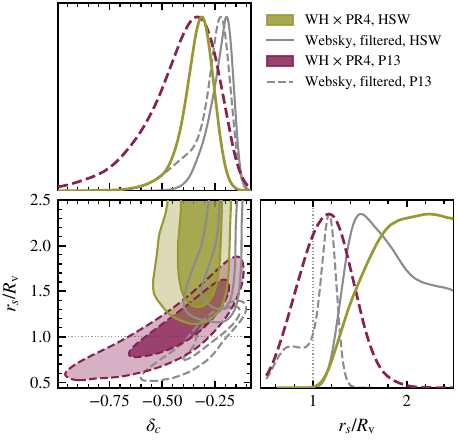}
\caption{\label{fig:contours}Joint posterior of the central density contrast $\delta_c$ and the scale radius $r_s/R_{\rm v}$ for the WH voids on PR4 (filled contours) and for the filtered Websky template (open gray contours), with the HSW model in solid lines and the P13 model in dashed lines. The contours enclose
68\% and 95\% of the posterior probability, and the diagonal panels show the 1D marginalized posteriors normalized to their peak. The HSW contours are truncated by the upper prior bound $r_s/R_{\rm v} = 2.5$. The P13 posterior of the filtered template has a secondary mode at $r_s/R_{\rm v} \simeq 0.7$ along the $\delta_c$--$r_s$ degeneracy.}
\end{figure}

Figure~\ref{fig:params} shows the median values and 68\% credible intervals of $\delta_c$ and $r_s/R_{\rm v}$, together with the marginalized posterior distributions, for all the samples. Figure~\ref{fig:contours} shows the joint posteriors for the WH voids on PR4 and for the filtered Websky template. The two models yield consistent values of $\delta_c$ within $1\sigma$ for every sample, with $\delta_c = -0.32^{+0.06}_{-0.08}$ (HSW) and $-0.38^{+0.13}_{-0.19}$ (P13) for WH$\times$PR4. For the small ACT samples the posteriors are partly set by the prior: the HSW $\delta_c$ of WH$\times$ACT extends to $\delta_c = 0$, and the P13 $\delta_c$ of BOSS$\times$ACT (20 voids) to $\delta_c = -1$. 

For P13, the data constrain the scale radius, $r_s/R_{\rm v} = 1.14^{+0.28}_{-0.29}$ for WH$\times$PR4, with a strong $\delta_c$--$r_s$ degeneracy (Fig.~\ref{fig:contours}). For HSW, the posterior of $r_s$ extends to the upper edge of the prior for the PR4 and Websky profiles, and only a lower bound can be given ($r_s/R_{\rm v} > 1.34$ at 95\% for WH$\times$PR4). The two parameters do not describe the same scale (Sec.~\ref{sec:fit_method}). In terms of the radius $r_0$ at which the P13 density contrast vanishes, $r_0/R_{\rm v} = 1.96^{+0.51}_{-0.33}$ for WH$\times$PR4, consistent with this bound. The exception is BOSS$\times$PR4, where the low value of $S$ leaves $r_0$ unconstrained.

The Websky profiles allow us to isolate the effect of the filter. Fitting the noiseless Websky convergence around the same voids, the filtered template yields shallower central underdensities ($\delta_c = -0.22^{+0.04}_{-0.07}$ for HSW and $-0.25^{+0.06}_{-0.13}$ for P13) than the unfiltered map ($-0.42^{+0.07}_{-0.10}$ and $-0.44^{+0.09}_{-0.13}$, respectively). Since the two profiles differ only by the Wiener filter, which reduces the central convergence by about 40\% (Sec.~\ref{sec:res_websky}), this is a deterministic effect of the filter rather than a statistical fluctuation. The P13 scale radius, instead, changes little ($r_s/R_{\rm v}= 1.12$ vs.\ $1.19$). The like-for-like comparison is therefore between WH$\times$PR4 and the filtered template. The observed voids have deeper central underdensities by a factor of $\simeq 1.5$ for both models, at the $1$--$1.5\sigma$ level ($1.4\sigma$ for P13 in the joint $\delta_c$--$r_s$ plane, from the distribution of the parameter differences).

\section{Discussion and Conclusions}
\label{sec:Conclusions}

In this work we have tested, in both observations and simulations, the use of cluster-derived void samples jointly with CMB convergence maps. Stacking the Planck PR4 convergence around 641 voids identified in the WH cluster catalog, we detect the lensing imprint of cosmic voids at $3.6\sigma$ (Figure~\ref{fig:prof_pr4}). This signal probes the projected mass of the voids directly and can therefore be used to test current cosmological scenarios.

We have compared the results obtained with voids derived from different data sets, lensing maps and profile estimators, finding a consistent scenario. Voids identified in the BOSS galaxy sample give a $1.2\sigma$ signal (Figure~\ref{fig:prof_pr4}) on the same map using 148 voids. The signal is stable across the Planck lensing products (Figure~\ref{fig:planck_maps}), the two profile estimators (Figure~\ref{fig:estimators}) and the construction of the multi-seed catalog (Figure~\ref{fig:concat}), and ACT DR6 on the common ACT$\cap$PR4 footprint gives a profile consistent with PR4 on the same voids (Figure~\ref{fig:act}). With only $\sim600$ objects, voids derived from cluster data thus yield a significant convergence signal.

The comparison with the $\Lambda$CDM Websky simulation, using halos with the same abundance as the observed cluster sample, gives results consistent with the observations (Table~\ref{tab:detections}). This test is important for two reasons. On the one hand, it shows that the CMB lensing signal of voids can be studied using clusters as tracers for void identification. On the other hand, it provides a reference model for future, deeper surveys.

Fitting the profiles with the empirical HSW and P13 models, we find that the Wiener filter of the lensing map roughly halves the fitted central density contrast. On the noiseless Websky map around the same voids, $\delta_c$ goes from $-0.42$ to $-0.22$ (HSW) and from $-0.44$ to $-0.25$ (P13), while the void scale changes little ($r_s/R_{\rm v} = 1.19$ vs.\ $1.12$ for P13) (Figure~\ref{fig:contours}). The fitted $\delta_c$ is therefore an effective, filter-dependent parameter, which must be compared with simulations processed in the same way as the data. Compared in this way, the WH $\times$ PR4 voids, $\delta_c = -0.38^{+0.13}_{-0.19}$ and $r_s/R_{\rm v} = 1.14^{+0.28}_{-0.29}$ (P13), agree with the filtered Websky prediction within $1.4\sigma$ in the joint $(\delta_c, r_s)$ plane. At the current signal-to-noise, the inner slope of the HSW profile is set by the prior and its scale radius is only bounded from below  ($r_s/R_{\rm v} > 1.34$ at 95\%). The simpler P13 profile is sufficient to describe these voids.

Cluster-derived large voids thus open the possibility of useful cosmological tests, such as the growth of structure in underdense regions. Deeper cluster catalogs and lower-noise lensing maps, such as those from Simons Observatory, will increase the signal-to-noise of this measurement. A simulation-based inference calibrated on mocks would also include the map filtering, mask and noise directly, removing the need for empirical profiles. This would allow constraints on the evolution of structure in the Universe directly from the most underdense regions.

\section*{Data and code availability}
\label{sec:availability}
The void stacking and covariance pipeline used in this work, \textsc{VACIOS}, is publicly available at \url{https://github.com/facutoscano/VACIOS}; the version used for this paper is tagged as v1.0.0. The voids were identified with the public \textsc{Sparkling} code. Maximum likelihood estimation of the profile parameters was performed using a wrapper around the \texttt{emcee} python package (Caporaso et al. in prep.). The WH cluster catalog, the BOSS DR12 galaxy catalog, the \textit{Planck} PR3 and PR4 and ACT DR6 lensing products, and the Websky simulations are publicly available (Sec.~\ref{sec:Data}); the ACT-like reconstruction of the Websky extragalactic foregrounds was provided by GM. The void catalogs, stacked profiles, profile-fitting code and posterior samples derived in this work are available from the corresponding author upon reasonable request.

\section*{CRediT authorship contribution statement}
\label{CrediT}
Author contributions follow the CRediT (Contributor Roles Taxonomy) system \citep{Brand2015}.

\textbf{F. Toscano:} Conceptualization, Methodology, Software, Formal analysis, Investigation, Writing-Original Draft, Visualization, Writing-Review \& Editing. \textbf{F. Caporaso:} Methodology, Formal Analysis, Investigation, Writing-Original Draft, Visualization. \textbf{D. Garcia Lambas:} Conceptualization, Methodology, Validation, Writing-Review \& Editing, Visualization, Supervision, Funding acquisition. \textbf{A. N. Ruiz:} Investigation, Resources, Data Curation, Writing-Review \& Editing. \textbf{M. Makler:} Writing-Review \& Editing, Supervision, Funding acquisition. \textbf{G. Marques:} Resources, Data Curation, Writing-Review \& Editing. \textbf{M. de los Rios:} Writing-Review \& Editing.

\section*{AI usage disclosure}
Anthropic Claude models were used as coding assistants for the code, tests, documentation and in order to improve the clarity and correctness of the text: mostly Claude Opus 5.5 and Claude Sonnet 5.5 were used. All AI-assisted changes to the code, tests and documentation went through pull requests reviewed by the author(s), and were checked by the tests and validation suites included in the public repository (Sec.~\ref{sec:availability}). 

The author(s) take(s) full responsibility for the content of the published article. 

\begin{acknowledgments}
This work was partially supported by the Consejo Nacional de Investigaciones Científicas y Técnicas (CONICET, Argentina) under grant PIP 11220250100796CO, and by the Secretaría de Ciencia y Tecnología de la Universidad Nacional de Córdoba (SECyT-UNC, Argentina) under grant Consolidar. This project has also received partial financial support from the European Union's Horizon 2020 Research and Innovation programme under the Marie Sk\l{}odowska-Curie grant agreement No.~734374 (LACEGAL). FT acknowledges the support of a CONICET doctoral fellowship.
The numerical computations were performed on the computer clusters of the Instituto de Astronom\'ia Te\'orica y Experimental (IATE, CONICET-UNC).
FT thanks Dante Paz and Nelson Padilla for useful comments and discussion. 
Some of the results in this paper have been derived using the \texttt{healpy}~\cite{Zonca2019} and \texttt{HEALPix}~\cite{Healpix} packages. 
\end{acknowledgments}

\bibliography{references}

\end{document}